\documentclass[aps,prd,reprint,amsmath,amssymb,floatfix,nofootinbib,superscriptaddress]{revtex4-2}
\usepackage{graphicx}
\graphicspath{{figures/}}
\usepackage{bm}
\newcommand{\fr}{\bar f_r}
\newcommand{\ft}{\bar f_\theta}
\newcommand{\fp}{\bar f_\phi}
\begin{document}
\lefthyphenmin=2
\righthyphenmin=3
\title{Imprint of a transient resonance in gravitational waves from a chaotic orbit}
\author{Wenfu Cao}
\email{202411100001@stu.ujn.edu.cn}
\affiliation{School of Physics and Technology, University of Jinan, 336 West Road of Nan Xinzhuang, Jinan, Shandong 250022, China}
\author{Li Huang}
\email{lihuang@ynnu.edu.cn}
\affiliation{School of Physics and Electronic Information, Yunnan Normal University, Kunming 650500, China}
\author{Hongsheng Zhang}
\email[Corresponding author: ]{sps\_zhanghs@ujn.edu.cn}
\affiliation{School of Physics and Technology, University of Jinan, 336 West Road of Nan Xinzhuang, Jinan, Shandong 250022, China}

\begin{abstract}
Bound orbits in non-integrable spacetimes can linger temporarily near resonant islands and move in a nearly regular manner, and whether the orbital information carried by such a transient resonance survives in gravitational radiation has remained unclear.
We report the first recovery of a resonant frequency ratio from the gravitational-wave spectrum of a transient resonance.
For a neutral test particle orbiting a magnetized Schwarzschild black hole, we identify an interval of near-$3{:}5$ motion and compute both gravitational-wave polarizations in the mass quadrupole approximation.
After we align the initial azimuthal angles of successive return segments, both polarizations recur in nearly the same pattern, which reflects the approximate recurrence of the radiating source configuration.
The complex Fourier amplitudes of the original waveforms further reveal that selected frequency components accumulate coherently across successive returns, while the corresponding spectral peaks lie near integer linear combinations of the mean orbital frequencies.
Once we identify the harmonic indices from orbital information, three spectral peak frequencies yield a radial-to-polar frequency ratio of 0.60001, close to the resonant value of 3/5.
These results demonstrate that the gravitational-wave spectrum retains the dynamical information of a transient orbital resonance through coherent harmonic structures, and they offer a probe of orbital non-integrability in gravitational radiation.
\end{abstract}
\maketitle

\section{Introduction}
A generic bound orbit around a Kerr black hole involves radial and polar oscillations as well as motion about the symmetry axis. The radius $r$ varies between pericenter and apocenter, the polar angle $\theta$ varies between two turning points, and the azimuthal angle $\phi$ advances around the axis. These orbital motions govern the time evolution of the source multipole moments. For a bound Kerr geodesic with coordinate-time frequencies $f_r$, $f_\theta$, and $f_\phi$, the radiation contains harmonics at $nf_r+kf_\theta+mf_\phi$, where $n$, $k$, and $m$ are integers~\cite{DrascoHughes2004}. Black hole perturbation calculations show that eccentricity and inclination also affect the distribution of radiated power among the harmonics~\cite{Drasco2009}.

Periodic orbits illustrate how orbital geometry shapes the radiation. A bound eccentric equatorial orbit closes when its azimuthal and radial frequencies have a rational ratio. In the strong-field regime, a particle can trace several lobes and whirl around the black hole near pericenter before moving outward toward apocenter~\cite{LevinPerezGiz2008}. For an inclined Kerr orbit, a rational radial-to-polar frequency ratio allows the radial and polar phases to return together, although the azimuthal angle need not return to its initial value~\cite{GrossmanLevinPerezGiz2012}. Gravitational waveforms from periodic orbits have also been studied in quantum-corrected and regular black hole models~\cite{TuZhuWang2023,HuangHolonomy2025,WangCauchy2025}.

Inferring orbital frequencies from a spectrum requires identifying the harmonic indices of the measured peaks. For example, peaks that depend only on $f_r$ and $f_\phi$ leave $f_\theta$ undetermined. Resonance introduces an additional ambiguity because distinct harmonic combinations can become degenerate in frequency. At an exact $3{:}5$ resonance, the fifth radial harmonic and the third polar harmonic have the same frequency, $5f_r=3f_\theta$. On a resonant Kerr orbit, interference between harmonics at the same frequency makes the radiated flux depend on the relative initial phase of the radial and polar motions~\cite{Flanagan2014}. Near resonance, the ability to resolve neighboring spectral peaks depends on their frequency separation and the available waveform duration.

The dynamical mechanisms through which an orbit approaches and evolves near a resonance are also important for understanding its gravitational-wave signatures. In an extreme-mass-ratio inspiral, radiation reaction slowly changes the orbital frequencies. During a resonance crossing, the gravitational self-force can change the evolution of the orbital constants and hence the gravitational-wave phase accumulated after the crossing~\cite{FlanaganHinderer2012}. Levati et~al.\ compared inspiral models with one or several resonance crossings and found larger waveform differences  at higher eccentricities for the configurations considered~\cite{Levati2025}. In a non-integrable system, resonant islands can form a chain on a Poincar\'e section. An inspiraling orbit crossing the chain can exhibit a plateau in the radial-to-polar frequency ratio~\cite{Apostolatos2009,Lukes2010}. Models with approximate radiation reaction also predict sudden changes in gravitational-wave frequency during an island crossing~\cite{Destounis2021,Destounis2023}. Several frequencies can change together when the orbit crosses a chaotic layer surrounding an island near a rotating boson star~\cite{DestounisBoson2023}. Resonant islands and chaotic layers can also arise in conservative models, for example around a rotating black hole with a matter halo~\cite{DestounisFernandes2026}. In the conservative system considered here, a chaotic orbit temporarily lingers near a resonant island chain before departing from its vicinity, while conserving both energy and axial angular momentum.

Orbital chaos affects both gravitational waveforms and their spectra. Radiation from a spinning particle on a chaotic orbit near a black hole can span a wide frequency range~\cite{Kiuchi2004}. Using time-domain solutions of the Teukolsky equation, Zelenka et~al.\ distinguished regular and chaotic spinning-particle orbits through recurrence analysis of the strain~\cite{Zelenka2020}. Yuan et~al.\ found that nearby regular and chaotic orbits can have strong peaks at similar frequencies even when the power between peaks and the spectral shapes differ~\cite{Yuan2026}. Zhang and An found narrow peaks superposed on a broad continuous background for chaotic orbits in a model with a conformal anomaly correction and an external confining potential~\cite{ZhangAn2026}.

Of particular relevance to the present work, Kiuchi et al. compared the gravitational radiation emitted during two different intervals of the same chaotic orbit in the gravitational field of a point mass and a disk~\cite{KiuchiDisk2007}.
During an interval of orbital stickiness, characterized by nearly regular motion, distinct peaks persisted in the gravitational-wave energy spectrum. During a more strongly chaotic interval, the spectrum exhibited a flatter low-frequency background.
However, how the approximate regularity of orbital motion during resonance stickiness is encoded in gravitational radiation remains unclear. In particular, it is important to understand why distinct spectral peaks persist during such intervals and whether these peaks retain information about the underlying orbital resonance.

We address this question in the magnetized Schwarzschild spacetime. In the Ernst solution, an external magnetic field changes the spacetime geometry, coupling the radial and polar motions even for a neutral test particle.
For suitable initial conditions, the orbit can be chaotic~\cite{Ernst1976,Karas1992,LiWu2019}.
Gravitational radiation from periodic orbits and quasi-circular inspirals in the magnetized Schwarzschild spacetime has also been investigated~\cite{Ahmed2026,Hu:2026way}.
In our earlier work~\cite{CaoSWFR2026}, we introduced the sliding-window frequency ratio (SWFR) method to estimate the local radial-to-polar frequency ratio from orbital oscillation counts. Here, we employ this method together with a Poincar\'e  section to identify a near-resonant interval of a nonequatorial orbit and analyze the gravitational radiation emitted over the same coordinate-time interval. We investigate the approximate recurrence of the gravitational waveforms after azimuthal alignment, examine the coherent accumulation of selected Fourier components across successive returns, and explore the recovery of the resonant frequency ratio from the resulting spectral peaks.

Section~\ref{sec:model} describes the orbital dynamics, the waveform calculation, and the selection of the near-$3{:}5$ interval. Section~\ref{sec:inversion} identifies three spectral peaks with the aid of orbital information and infers the frequency ratio from their measured positions. Section~\ref{sec:wave_results} examines how waveform recurrence and coherent accumulation across successive returns can account for the persistence of these peaks. Section~\ref{sec:discussion} summarizes the results and discusses the limitations of the analysis.

\section{Orbital model, gravitational waves, and the near-resonant interval}\label{sec:model}
We compare the orbital motion and its gravitational radiation over the same coordinate-time interval. We integrate the orbit in proper time $\tau$ and use coordinate time $t$ to calculate the two wave polarizations in the mass quadrupole approximation. We select the near-resonant interval using the sliding-window frequency ratio (SWFR) method and examine its island structure on a Poincar\'e section.

\subsection{Geodesic equations and initial conditions}
We use geometric units, $G=c=1$, and measure lengths and times in units of the black hole mass $M$. We set $M=1$ in the calculation. We divide the canonical momenta by the particle's rest mass $\mu$, so $E=-p_t$ and $L=p_\phi$ are the energy and axial angular momentum per unit rest mass. We include $\mu$ explicitly in the wave amplitude. Let $F=1-2/r$ and $\Lambda=1+B^2r^2\sin^2\theta/4$, where $B$ is the magnetic field parameter. The line element of the magnetized Schwarzschild spacetime and the reduced Hamiltonian for a neutral particle are~\cite{Ernst1976}
\begin{align}
 ds^2={}&\Lambda^2(-Fdt^2+F^{-1}dr^2+r^2 d\theta^2)
 +\Lambda^{-2}r^2\sin^2\theta\,d\phi^2,\nonumber\\
 2H={}&\Lambda^{-2}(-E^2/F+Fp_r^2+p_\theta^2/r^2)
 +\frac{\Lambda^2 L^2}{r^2\sin^2\theta}=-1 .
 \label{eq:ham}
\end{align}
Along the timelike geodesic, $dt/d\tau=E/(\Lambda^2 F)>0$. We evolve $t$ and the accumulated azimuth $\phi$ together with the other orbital variables. We take $E=0.97$, $L=3.6$, $B=0.0045$, and $(r,\theta,\phi,p_r)=(5.8,\pi/2,0,0)$ initially. The initial $p_\theta$ is the positive root of Eq.~(\ref{eq:ham}). We integrate Hamilton's equations with an eighth-order Runge--Kutta method using a fixed proper-time step $\Delta\tau=0.1\,M$ up to $\tau=10^6\,M$. We locate the orbital turning points by cubic Hermite interpolation. Since $dt/d\tau$ varies along the orbit, equal proper-time steps correspond to unequal coordinate-time intervals. For the waveform and its spectrum, we use cubic Hermite interpolation to obtain the orbital state at equally spaced coordinate times with $\Delta t=1\,M$.

\subsection{Mass quadrupole from the orbit}
The particle follows a geodesic of the magnetized Schwarzschild spacetime. To estimate its gravitational waves, we use the mass quadrupole formula in the numerical kludge approach~\cite{Babak2007}. At each point on the orbit we treat $r,\theta,\phi$ as spherical coordinates in a three-dimensional Euclidean space. The corresponding Cartesian position is
\begin{equation}
 \bm{x}=r(\sin\theta\cos\phi,\,
             \sin\theta\sin\phi,\,\cos\theta).
 \label{eq:source-map}
\end{equation}
We use this auxiliary space to construct the source quadrupole. Since this spacetime is not asymptotically flat, the far-field waveform obtained with the flat-spacetime quadrupole formula is an approximation. We neglect wave scattering by spacetime curvature and radiation reaction on the orbit.

The indices $a,b$ label the $x,y,z$ directions. We sum over repeated spatial indices. At a given time, the second mass moment of the point particle is $Q_{ab}=\mu x_a x_b$, with trace $Q_{cc}=\mu r^2$. Subtracting the isotropic part gives the trace-free mass quadrupole
\begin{equation}
 I_{ab}=Q_{ab}-\tfrac13\delta_{ab}Q_{cc}
       =\mu(x_a x_b-\tfrac13\delta_{ab}r^2).
 \label{eq:source-stf}
\end{equation}
In the quadrupole approximation, the far-field wave amplitude depends on the second derivative of the mass quadrupole with respect to source time. We take coordinate time $t$ as the source time. Since we integrate the orbit in proper time $\tau$, we convert proper-time derivatives of the position into coordinate-time derivatives. Write $u^t=dt/d\tau$, and let a prime denote a derivative with respect to $\tau$. By the chain rule, the velocity $\bm v=d\bm x/dt$ and acceleration $\bm a=d\bm v/dt$ in the auxiliary space are
\begin{equation}
 \bm v=\frac{\bm x'}{u^t},\qquad
 \bm a=\frac{\bm x''}{(u^t)^2}
       -\frac{\bm x'(u^t)'}{(u^t)^3}.
 \label{eq:coordinate-acceleration}
\end{equation}
At each sample time we evaluate the first and second proper-time derivatives of $r$, $\theta$, and $\phi$ from Hamilton's equations and their derivatives. We convert them to coordinate-time derivatives using $u^t$ and $(u^t)'$. Differentiating the Cartesian coordinate map in Eq.~(\ref{eq:source-map}) then gives $\bm v$ and $\bm a$, as in Eq.~(\ref{eq:coordinate-acceleration}). Differentiating the product $x_a x_b$ twice with respect to $t$ gives
\begin{equation}
 D_{ab}\equiv\frac{d^2(x_a x_b)}{dt^2}
       =x_a a_b+a_a x_b+2v_a v_b .
 \label{eq:source-dd}
\end{equation}
We use $D_{ab}$ below to calculate both polarizations.

\subsection{Gravitational-wave polarizations and azimuthal harmonic decomposition}
The two gravitational-wave polarizations describe stretching and compression in the transverse plane, perpendicular to the direction of propagation. Let $\bm n$ be the unit vector from the source to the observer and $D_{\rm obs}$ the distance between them. We can project a vector $\bm u$ onto this plane by subtracting its component $(\bm n\cdot\bm u)\bm n$ along the line of sight. In component form, the projection operator is $P_{ab}=\delta_{ab}-n_a n_b$, where $n_a$ and $n_b$ are components of $\bm n$. In geometric units, the transverse-traceless (TT) strain in the far field is
\begin{align}
 h^{\rm TT}_{ab}(t_{\rm obs})
 &=\frac{2}{D_{\rm obs}}
  \left(P_{ac}P_{bd}-\tfrac12P_{ab}P_{cd}\right)
  \ddot I_{cd}(t_{\rm ret}),\nonumber\\
 t_{\rm ret}&=t_{\rm obs}-D_{\rm obs}.
 \label{eq:wave-tt}
\end{align}
Here $t_{\rm obs}$ is the time of observation, $t_{\rm ret}$ is the corresponding time of emission, and dots denote derivatives with respect to the source coordinate time. In physical units the prefactor is $2G/(c^4D_{\rm obs})$ and the travel time is $D_{\rm obs}/c$. As this delay is constant, we label the waveform by the source time $t$. In Eq.~(\ref{eq:wave-tt}), $P_{ac}P_{bd}$ projects both tensor indices onto the transverse plane, and the second term removes the trace in that plane. Since $P_{ac}P_{bc}=P_{ab}$ and $P_{cc}=2$, terms proportional to $\delta_{cd}$ cancel. We can therefore calculate both polarizations directly from the second derivative of $Q_{ab}$, which is $\mu D_{ab}$.

We take the magnetic field axis as the $z$ axis. The line of sight makes a fixed angle with this axis, $\iota=60^\circ$. By axial symmetry we can set the observer's azimuth to zero, placing $\bm n$ in the $x$--$z$ plane. We choose two perpendicular unit vectors $\bm p,\bm q$ in the plane normal to $\bm n$. The three vectors are
\begin{align}
 \bm n&=(\sin\iota,0,\cos\iota),\nonumber\\
 \bm p&=(\cos\iota,0,-\sin\iota),\qquad \bm q=(0,1,0).
\end{align}
We take $\bm p$ and $\bm q$ as the $X$ and $Y$ axes in the transverse plane. The particle's projected coordinates are $X=\bm p\cdot\bm x=x\cos\iota-z\sin\iota$ and $Y=\bm q\cdot\bm x=y$. The projected components of $D_{ab}$ are $D_{XX}=p_ap_bD_{ab}$ along $X$, $D_{YY}=q_aq_bD_{ab}$ along $Y$, and the mixed component $D_{XY}=p_aq_bD_{ab}$. Equation~(\ref{eq:wave-tt}) then gives the strain matrix in this plane,
\begin{equation}
 \left.h^{\rm TT}\right|_{X,Y}
 =\frac{\mu}{D_{\rm obs}}
 \begin{pmatrix}
    D_{XX}-D_{YY} & 2D_{XY}\\
    2D_{XY} & D_{YY}-D_{XX}
 \end{pmatrix}.
 \label{eq:screen-tensor}
\end{equation}
The plus polarization $h_+$ stretches one axis while compressing the other. Its amplitude depends on the difference $D_{XX}-D_{YY}$. The principal axes of the cross polarization $h_\times$ are rotated by $45^\circ$ relative to the plus axes, and its amplitude depends on $2D_{XY}$. Writing $h_A=(\mu/D_{\rm obs})H_A$ for $A=+,\times$, we factor out $\mu/D_{\rm obs}$ and obtain
\begin{align}
 H_+&=\frac{d^2(X^2-Y^2)}{dt^2}
    =(p_a p_b-q_a q_b)D_{ab},\nonumber\\
 H_\times&=2\frac{d^2(XY)}{dt^2}=2p_a q_bD_{ab}.
 \label{eq:pol}
\end{align}
Here, $p_a p_b D_{ab}$ and $q_a q_b D_{ab}$ give the components of $D_{ab}$ along the two polarization axes. Their difference gives $H_+$. With $C=\cos\iota$ and $S=\sin\iota$, the expressions we use to calculate the waveforms are
\begin{align}
 H_+&=C^2D_{xx}+S^2D_{zz}-2CS D_{xz}-D_{yy},\nonumber\\
 H_\times&=2(CD_{xy}-SD_{yz}).
 \label{eq:wave-components}
\end{align}

The azimuthal harmonic index $m$ describes how the phase of a radiation component changes as the source rotates about the $z$ axis. Let $\mathrm{i}$ denote the imaginary unit, with $\mathrm{i}^2=-1$. A rotation by $\alpha$ multiplies $x+\mathrm{i}y$ by $\mathrm{e}^{\mathrm{i}\alpha}$ and leaves $z$ unchanged. The phase of $z(x+\mathrm{i}y)$ therefore advances by $\alpha$. Its real and imaginary parts form the $|m|=1$ group. The phase of $(x+\mathrm{i}y)^2$ advances by $2\alpha$, and its real and imaginary parts form the $|m|=2$ group. The terms $z^2$ and $x^2+y^2$ are unchanged by the rotation and belong to the $m=0$ group. Let $A_0=D_{zz}-(D_{xx}+D_{yy})/2$ and $A_2=(D_{xx}-D_{yy})/2$. The contributions from the three azimuthal groups to each polarization are
\begin{align}
 (H_+,H_\times)_{0}&=(S^2A_0,\,0),\nonumber\\
 (H_+,H_\times)_{|m|=1}&=(-2CS D_{xz},\,-2S D_{yz}),\nonumber\\
 (H_+,H_\times)_{|m|=2}&=((1+C^2)A_2,\,2C D_{xy}).
 \label{eq:wave-groups}
\end{align}
Summing the three azimuthal contributions gives each full polarization, $H_+$ or $H_\times$. For regular quasiperiodic motion, the azimuth $\phi(t)$ contains a term that grows at the mean rate $2\pi f_\phi$ and bounded terms that depend on the radial and polar phases. The source terms $xz$ and $yz$ contain $\cos\phi$ and $\sin\phi$, respectively, so their frequencies have azimuthal contributions $\pm f_\phi$. The factors $\cos 2\phi$ and $\sin 2\phi$ in $x^2-y^2$ and $2xy$ give contributions $\pm 2f_\phi$. For regular quasiperiodic motion, the radial and polar dependence of the quadrupole terms introduces harmonics at integer combinations of the radial and polar frequencies. Together with the azimuthal dependence, this gives frequency components of the form \(nf_r+kf_\theta+mf_\phi\). Motivated by the nearly regular motion during resonance stickiness, we use the corresponding combinations of the mean orbital frequencies as candidate spectral peak frequencies over the finite near-resonant interval, as summarized in Table~\ref{tab:azimuth-frequencies}.

\begin{table}[htb]
\caption{Azimuthal groups of the mass quadrupole and their candidate peak frequencies. The middle column lists the source terms before the two time derivatives are taken. The indices $n,k$ are integers. The absolute value gives the positive frequency in the one-sided power spectrum.}
\label{tab:azimuth-frequencies}
\begin{ruledtabular}
\begin{tabular}{ccc}
Group & Quadrupole term & Candidate frequency\\
\hline
$m=0$   & $2z^2-x^2-y^2$ & $\lvert n\fr+k\ft\rvert$\\
$|m|=1$ & $xz,\;yz$      & $\lvert n\fr+k\ft\pm\fp\rvert$\\
$|m|=2$ & $x^2-y^2,\;2xy$ & $\lvert n\fr+k\ft\pm2\fp\rvert$
\end{tabular}
\end{ruledtabular}
\end{table}

The azimuthal group fixes the absolute value $|m|$ of the azimuthal coefficient. To see which of these combinations lie near resolvable peaks, we examine the power spectrum of the waveform over the near-resonant interval.

\subsection{Selecting the near-resonant interval}
\begin{figure*}[tp]
 \centering
 \includegraphics[width=0.935\textwidth]{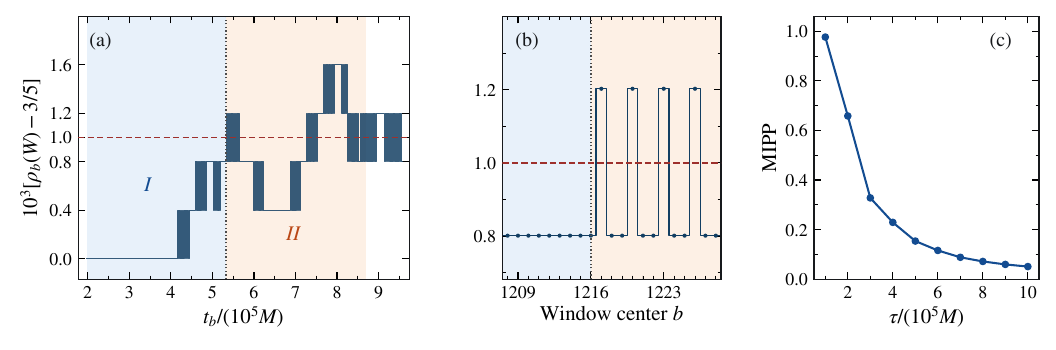}
 \caption{(a) Sliding-window frequency ratio for $W=900$, plotted as the deviation from $3/5$ in units of $10^{-3}$. Blue and orange shading mark intervals $I$ and $II$. (b) The same deviation near the last selected center, $b=1216$ (vertical dotted line). Each dot marks one window. The red dashed line in (a) and (b) shows the upper limit of the selection band. All measured deviations are nonnegative. (c) Cumulative MIPP for the two nearby orbits.}
 \label{fig:orbit_diagnostics}
\end{figure*}

The SWFR method estimates the local frequency ratio by counting radial and polar oscillations within a time window~\cite{CaoSWFR2026}. We identify a pericenter when $p_r$ changes from negative to positive. Two successive pericenters mark one radial period. For the polar motion, we count only turning points at which $p_\theta$ changes from negative to positive. Two successive turning points of this type mark one polar period. We number the pericenters starting at zero, denote the time of pericenter $b$ by $t_b$, and let $C_b$ be the total count of these polar turning points up to $t_b$. We center a window of $W$ radial periods on pericenter $b$, with $W$ even. Dividing $W$ by the polar count in that window gives the local frequency ratio
\begin{equation}
 \rho_b(W)=\frac{W}{C_{b+W/2}-C_{b-W/2}}.
\end{equation}
We use $W=900$. The first complete window extends from pericenter 0 to pericenter 900, so its center is pericenter 450. We move the window forward by one radial period at a time and select the longest sequence of consecutive centers satisfying $|\rho_b(W)-3/5|<10^{-3}$. The sequence runs from center 450 to center 1216 and contains 767 centers [Fig.~\ref{fig:orbit_diagnostics}(a)]. The polar count is an integer, so the ratio changes in steps. The selected windows contain 1498, 1499, or 1500 polar turning points of the chosen type. At centers 1216 and 1217 the count changes from 1498 to 1497, and the ratio crosses the upper limit [Fig.~\ref{fig:orbit_diagnostics}(b)]. We define interval $I$ by the first and last centers of this sequence. It spans 766 radial periods. The first center is also the earliest one available, so the orbit may have approached the resonance earlier.

\begin{figure*}[tp]
 \centering
 \includegraphics[width=0.935\textwidth]{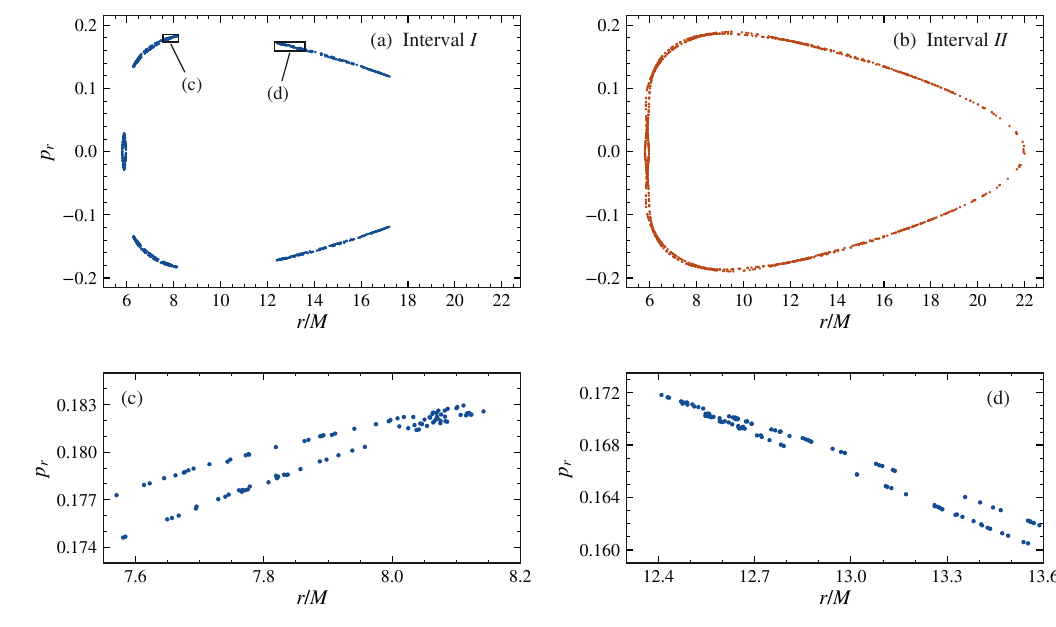}
 \caption{Poincar\'e sections at $\theta=\pi/2$ with $p_\theta>0$ in two successive intervals of equal duration. (a) In interval $I$, the crossings form five groups. (b) In interval $II$, the gaps between groups partly fill in. Panels (c) and (d) enlarge the two boxes in (a) using the same coordinates $(r/M,p_r)$. Each dot represents one crossing.}
 \label{fig:orbit}
\end{figure*}

We label the two bounding pericenters $a=450$ and $b=1216$. Their coordinate times are $t_a=197572.596\,M$ and $t_b=533135.075\,M$, and their accumulated azimuthal angles are $\phi_a$ and $\phi_b$. The duration of $I=[t_a,t_b)$ is $T_I=t_b-t_a=335562.479\,M$.
We divide the radial count, the polar count, and the number of turns in azimuth by $T_I$ to obtain finite-time estimates of the three mean orbital frequencies, in cycles per $M$,
\begin{align}
 (\fr,\ft,\fp) &=
 \frac{1}{T_I}\left(b-a,\ C_b-C_a,\ \frac{\phi_b-\phi_a}{2\pi}\right)\nonumber\\
 &\approx (2.282734,\ 3.805551,\ 3.865888)\times10^{-3}.
 \label{eq:freq}
\end{align}
The direct count gives $\fr/\ft=766/1277\approx0.59984338$. Both endpoints are pericenters, but the polar phases there may differ. Even at an exact $3{:}5$ ratio, 766 radial periods would span $1276\tfrac{2}{3}$ polar periods, whereas the turning-point count is an integer.

Figure~\ref{fig:orbit}(a) shows the Poincar\'e section for interval $I$. The 1277 equatorial crossings cluster into five distinct groups. The two upper groups look like narrow arcs at this scale. The enlarged views in Figs.~\ref{fig:orbit}(c) and \ref{fig:orbit}(d) resolve two closely spaced branches in each arc. Every fifth crossing returns to the same group, consistent with stickiness near the $3{:}5$ resonant island chain. In the next interval of equal duration, $II=[t_b,t_b+T_I)$, the 1276 crossings extend into the gaps between the groups [Fig.~\ref{fig:orbit}(b)]. The largest radius on the section increases from $17.21\,M$ to $22.00\,M$. Some window centers in $II$ also satisfy the frequency-ratio criterion. We therefore use the SWFR to select the interval and the section to check whether the crossings remain confined to the five groups.

To test the long-term sensitivity to initial conditions, we increase the initial radius $r_0$ by $10^{-8}M$ and use Eq.~(\ref{eq:ham}) to find the new initial $p_\theta$. At each sampled proper time $\tau_j$ we take the values of $\cos\theta$ on the original and nearby orbits as a pair $(x_j,y_j)$. For each variable we divide $[-1,1]$ into 1000 bins of equal width. We calculate the entropies $H_x$ and $H_y$ of the two distributions and the joint entropy $H_{xy}$, using base-2 logarithms. The cumulative normalized mutual information for a particle pair (MIPP) is $(H_x+H_y-H_{xy})/H_{xy}$~\cite{CaoMIPP2025}. It falls from 0.97680 at $\tau=10^5\,M$ to 0.05115 at $\tau=10^6\,M$ [Fig.~\ref{fig:orbit_diagnostics}(c)]. The loss of correlation between the nearby orbits and the change in the Poincar\'e section in Fig.~\ref{fig:orbit} provide evidence of chaotic motion on long time scales.

\section{Recovering the orbital frequency ratio from gravitational-wave spectral peaks}\label{sec:inversion}
We now ask how closely the frequencies measured in the gravitational-wave spectrum of $I$ recover the $3{:}5$ ratio. We use the orbital averages and azimuthal groups to identify the harmonics.

\subsection{Resolving nearby spectral peaks}
We analyze the original waveforms along a fixed line of sight at an inclination of $\iota=60^\circ$. For each polarization, $H_+$ and $H_\times$, we subtract its sample mean, apply a Hann window~\cite{Harris1978}, and take the Fourier transform. We normalize the squared magnitude of each Fourier amplitude to obtain the one-sided power spectral density (PSD) for that polarization. We then add the two PSDs at the same frequency to obtain the total PSD, $S(f)=S_+(f)+S_\times(f)$.

Let $N$ be the number of samples, $\Delta t$ their spacing in coordinate time, and $w_j$ the window weight at time $t_j$, with $j=0,\ldots,N-1$. At positive frequencies below the Nyquist frequency, the total PSD is
\begin{equation}
 S(f)=\frac{2\Delta t}{\sum_jw_j^2}
 \sum_{A=+,\times}\left|\sum_jw_j(H_{A,j}-\langle H_A\rangle)
 \mathrm{e}^{-2\pi\mathrm{i} f t_j}\right|^2 .
 \label{eq:psd}
\end{equation}
Here $\langle H_A\rangle$ denotes the sample mean before windowing. A waveform of duration $T=N\Delta t$ has a characteristic frequency scale $1/T$. For interval $I$, $T=335563\,M$ and $1/T=2.98007\times10^{-6}$ cycles per $M$. Zero padding to the next power of two gives a finer grid on which to locate the peaks. We retain local maxima of $S(f)$ with PSD values of at least $0.5\%$ of the global maximum and rank them by $S(f_{\rm bin})$, where $f_{\rm bin}$ is the frequency of the corresponding grid point. To estimate the peak frequency $\nu$, we fit a parabola to the logarithm of the PSD at that point and its two neighbors. We focus on the two strongest spectral peaks (peaks 1 and 2) and an additional peak (peak 11). As shown below, their assigned harmonic combinations provide three linearly independent relations for the radial, polar, and azimuthal frequencies.

In the full interval, peaks 1 and 11 are separated by $6.14\times10^{-5}$ cycles per $M$. To examine how waveform duration affects our ability to resolve them, we compare waveforms with the same starting time and different end times. Near the $3{:}5$ resonance, three radial periods span about five polar periods. We therefore group the first 765 of the 766 radial periods in $I$ into 255 complete return segments of three radial periods each.

\begin{figure*}[tp]
 \centering
 \includegraphics[width=0.935\textwidth]{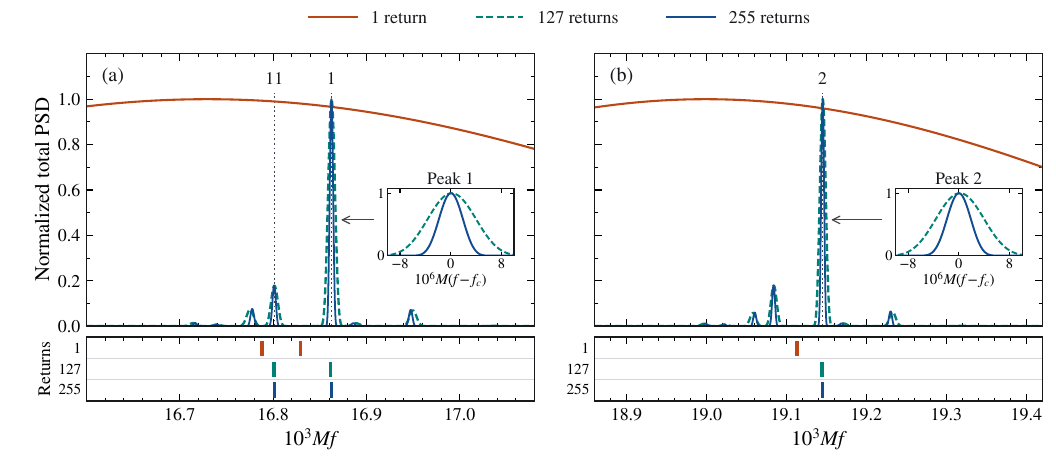}
 \caption{Total PSD near (a) peaks 1 and 11 and (b) peak 2. The waveforms start at pericenter 450 and end at pericenters 453, 831, and 1215 for 1, 127, and 255 returns, respectively. Each curve is normalized to its maximum in the band shown. Short marks below the panels show the orbital predictions for each duration. Dotted lines mark those for 255 returns. The insets enlarge peak 1 in (a) and peak 2 in (b) for 127 and 255 returns. Their horizontal coordinate is the frequency offset from the corresponding 255-return prediction $f_c$, in units of $10^{-6}/M$. Peak numbers refer to the full interval $I$.}
 \label{fig:spectra}
\end{figure*}

For one return segment, the separation of peaks 1 and 11 measured in $I$ is only $0.081$ times the frequency scale $1/T$ of that segment. The spectrum shows a single broad maximum [Fig.~\ref{fig:spectra}(a)]. For 127 and 255 returns, the separation is $10.24$ and $20.57$ times the respective $1/T$. The peaks are distinct after 127 returns and narrow further after 255 returns. For the inversion below, we use all of $I$, including the final radial period beyond the 255 returns.

\begin{figure*}[tp]
 \centering
 \includegraphics[width=0.935\textwidth]{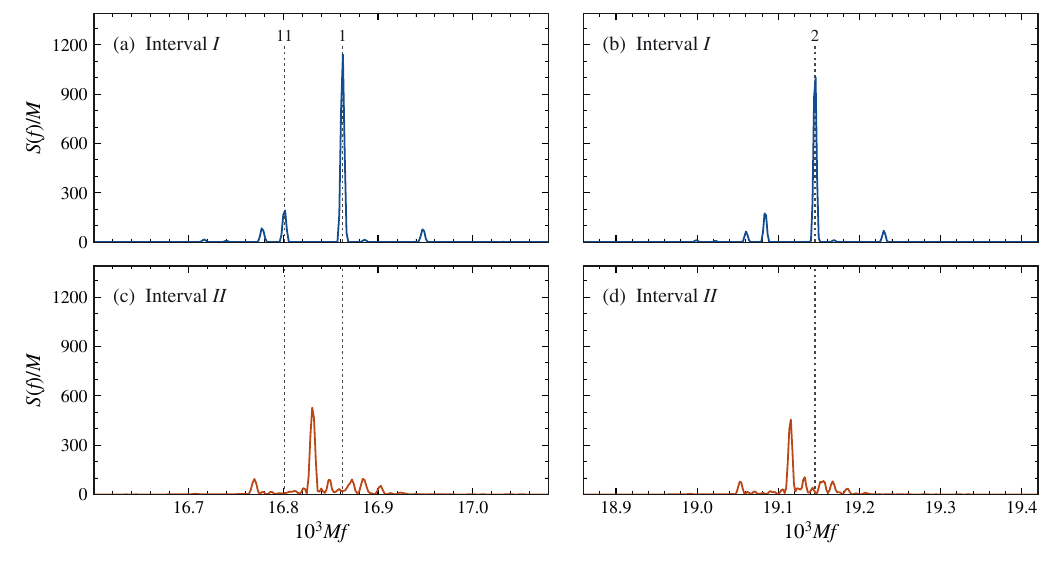}
 \caption{Total PSD of the original waveforms in the two equal-duration intervals of Fig.~\ref{fig:orbit}. The columns cover the bands in Fig.~\ref{fig:spectra} for $I$ (top) and $II$ (bottom). All four panels use the same PSD scale without normalizing by the peak height. Dotted lines mark the three peak frequencies measured in $I$. The strongest peaks in $II$ occur at lower frequencies.}
 \label{fig:interval_psd}
\end{figure*}

Do the peaks remain at the same frequencies in the next interval? Figure~\ref{fig:interval_psd} compares the full intervals $I$ and $II$ using Eq.~(\ref{eq:psd}). For each peak in $I$, we find the largest sampled PSD in $II$ within $1/T_I$ of its measured frequency. For peaks 1, 2, and 11, these values are about $2.0\%$, $2.5\%$, and $5.2\%$ of the respective peak heights in $I$. Both bands still contain prominent peaks. In each band the strongest peak in $II$ lies at a lower frequency and reaches about $46\%$ of the maximum PSD in $I$. The PSD close to the original frequencies is therefore much lower in $II$.

\subsection{Identifying the harmonics of three spectral peaks}
To identify the harmonic associated with a measured peak, we first determine which azimuthal group contributes most strongly at its frequency. We separate each polarization into the $m=0$, $|m|=1$, and $|m|=2$ groups using Eq.~(\ref{eq:wave-groups}). For each group we add the two polarization PSDs as in Eq.~(\ref{eq:psd}), obtaining the three group PSDs $S_0$, $S_1$, and $S_2$. At each peak of the total PSD we compare the three values at $f_{\rm bin}$. Table~\ref{tab:peaks} gives the group with the largest value and its share of $S_0+S_1+S_2$. For example, $|m|=2$ accounts for $99.9983\%$ of this sum at peak 1. We use the sum of group PSDs in this fraction because the total PSD also contains interference terms between groups within each polarization.

The dominant group allows an azimuthal term $\pm2\fp$ for peaks 1 and 2 and $\pm\fp$ for peak 11 (Table~\ref{tab:azimuth-frequencies}). We form candidate frequencies from the three mean orbital frequencies in $I$, taking $|n|,|k|\leq 6$ and both signs of $m$ allowed by the group. We use the characteristic frequency scale $1/T$ of the finite waveform as the matching tolerance. A positive candidate frequency passes this criterion if
\begin{equation}
 f_{\rm pred}=n\fr+k\ft+m\fp,\qquad
 |\nu-f_{\rm pred}|\leq 1/T .
\end{equation}

Consider the two closest predictions for peak 1 in Table~\ref{tab:peaks}, $4\fr+2\fp$ and $-\fr+3\ft+2\fp$. Subtracting the second from the first cancels the azimuthal term and gives $5\fr-3\ft$, which vanishes at an exact $3{:}5$ resonance. In interval $I$, the 766 complete radial periods and 1277 polar turning points of the selected type give
\begin{equation}
 5\fr-3\ft=(5\times766-3\times1277)/T_I=-1/T_I .
 \label{eq:alias}
\end{equation}
Here $T_I=335562.479\,M$ is the coordinate time between the two bounding pericenters, and $T=N\Delta t$ is the duration used in the spectral analysis. Their small difference arises from sampling the same interval on a uniform time grid. Equation~(\ref{eq:alias}) places the second prediction $1/T_I$ above the first. The first lies $0.066/T$ above the measured peak, and the second lies $1.066/T$ above it. Only the first combination, $(4,0,2)$, falls within the adopted tolerance.

For each peak, only one combination meets the criterion within the search range (Table~\ref{tab:peaks}). For peaks 1, 2, and 11, the predicted frequencies are $4\fr+2\fp$, $5\fr+2\fp$, and $4\fr+\ft+\fp$, respectively. The corresponding residuals $\delta$ are 0.066, 0.073, and 0.417. The next closest predictions lie just outside the tolerance for peaks 1 and 2. Thus the assignments depend on the finite-time orbital estimates and the choice of tolerance.

\begin{table}[tb]
\caption{Candidate frequency combinations for three peaks in interval $I$. For each peak, the two closest predictions $f_{\rm pred}$ in its dominant azimuthal group are listed. Both the measured peak frequency $\nu$ and $f_{\rm pred}$ are in units of $10^{-3}$ cycles per $M$. The rank and the power share are evaluated at the peak bin of the total PSD, and $\nu$ is obtained by interpolation. The dimensionless residual $\delta=T|\nu-f_{\rm pred}|$ gives the frequency difference in units of $1/T$. Combinations with $\delta\leq 1$ meet the matching criterion.}
\label{tab:peaks}
\small
\setlength{\tabcolsep}{2pt}
\begin{ruledtabular}
\begin{tabular}{crcrcrr}
Rank & $\nu$ & $|m|$ & Share (\%) & $(n,k,m)$ & $f_{\rm pred}$ & $\delta$\\
\hline
1 & 16.862515 & 2 & 99.9983 & $(4,0,2)$ & 16.862713 & 0.066\\
 & & &  & $(-1,3,2)$ & 16.865693 & 1.066\\
\noalign{\vskip 2pt}
2 & 19.145229 & 2 & 99.9976 & $(5,0,2)$ & 19.145447 & 0.073\\
 & & &  & $(0,3,2)$ & 19.148427 & 1.073\\
\noalign{\vskip 2pt}
11 & 16.801132 & 1 & 99.9892 & $(4,1,1)$ & 16.802376 & 0.417\\
 & & &  & $(-1,4,1)$ & 16.805356 & 1.417
\end{tabular}
\end{ruledtabular}
\end{table}

\subsection{Inferring the radial-to-polar frequency ratio}
Peaks 1 and 2 have the same azimuthal term and their radial indices differ by one. Subtracting their frequencies gives the radial frequency. Peak 11 provides the independent polar term. With the assigned indices, the frequencies inferred from the measured peaks, denoted by the superscript $\mathrm{inv}$, are
\begin{align}
 f_r^{\rm inv}&=\nu_2-\nu_1,\\
 f_\phi^{\rm inv}&=(\nu_1-4f_r^{\rm inv})/2,\\
 f_\theta^{\rm inv}&=\nu_{11}-4f_r^{\rm inv}-f_\phi^{\rm inv}.
\end{align}
For the full interval $I$, we obtain $(f_r^{\rm inv},f_\theta^{\rm inv},f_\phi^{\rm inv})\approx(2.282714,3.804446,3.865829)\times10^{-3}$ cycles per $M$. The inferred ratio is $f_r^{\rm inv}/f_\theta^{\rm inv}\approx0.60001224$, which differs from $3/5$ by $1.22\times10^{-5}$. The three peaks thus retain information about the resonance, provided that the harmonic indices can be identified.

\section{Waveform recurrence and coherent accumulation during transient resonance}\label{sec:wave_results}
To understand why the identified peaks persist, we examine how the radiation changes between successive returns. Near the $3{:}5$ resonance, three radial periods span about five polar periods. At the next return the particle reaches pericenter at nearly the same polar phase, but its azimuth about the magnetic field axis has changed. We first compare the two polarizations before and after aligning the starting azimuths. We then use the original waveforms to measure how the contributions from successive returns add at each selected frequency.

\subsection{Comparing waveforms every three radial periods}
In $I$, the 255 complete return segments extend from pericenter 450 to pericenter 1215. Each spans three radial periods and lasts between $1311.97$ and $1316.31\,M$. In $II$, we again start at the first pericenter and group successive radial periods in sets of three. This gives another 255 complete returns, from pericenter 1216 to pericenter 1981. We omit the incomplete return at the end of each interval. For segment $s$, with $s=1,\ldots,255$, let $\phi_s$ be its starting azimuth. For both intervals we use the same reference azimuth $\phi_1$, the azimuth at pericenter 450. At every sample in segment $s$, we replace $\phi(t)$ by $\phi_{\rm aligned}(t)=\phi(t)-(\phi_s-\phi_1)$. This rotates the whole segment about the magnetic field axis and brings its starting azimuth to $\phi_1$. We use Eq.~(\ref{eq:pol}) to recompute both polarizations along the original line of sight. This comparison tests how closely the source configuration repeats up to a rotation about the symmetry axis.

\begin{figure*}[p]
 \centering
 \includegraphics[width=0.97\textwidth]{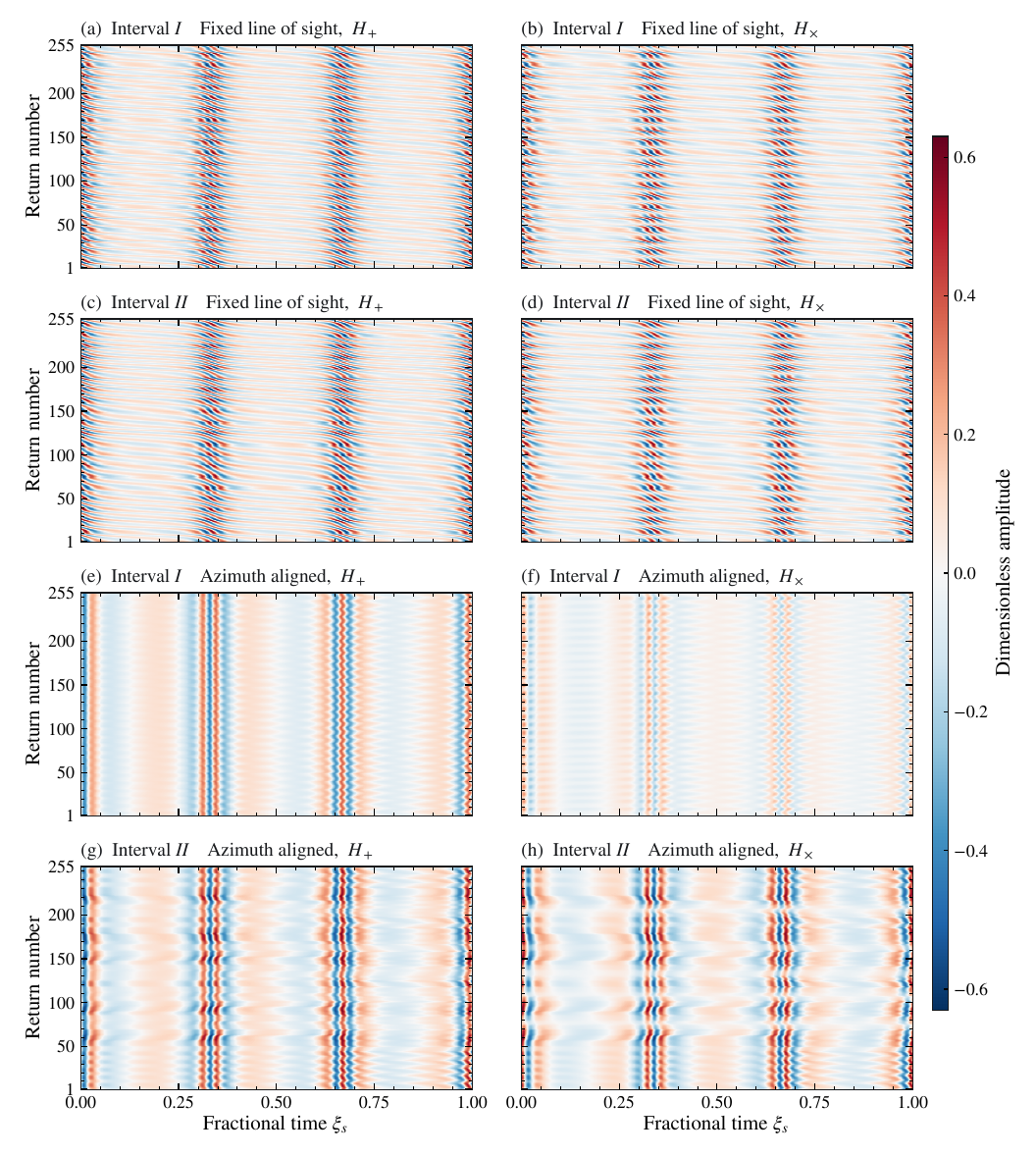}
 \caption{Plus (left) and cross (right) polarizations in intervals $I$ and $II$. Each panel contains 255 consecutive returns, ordered from bottom to top. Each row of pixels spans three radial periods. Panels (a)--(d) show the fixed line of sight. In (e)--(h) we align the source at the start of each return to its azimuth at pericenter 450 and recompute both polarizations. The spacing and strength of the bands vary more across returns in $II$. All panels share one color scale.}
 \label{fig:returns}
\end{figure*}

For Fig.~\ref{fig:returns}, we sample each return at 512 values of $\xi_s=(t-t_s)/P_s=j/512$, where $j=0,\ldots,511$ and $t_s$ and $P_s$ are the starting coordinate time and duration of segment $s$. Along the fixed line of sight, the diagonal bands are nearly evenly spaced in $I$ [panels (a) and (b)]. In $II$ their spacing and slope vary across returns [panels (c) and (d)].

After alignment, the peaks and troughs in $I$ recur at similar positions, especially near $\xi_s=1/3$ and $2/3$ [Fig.~\ref{fig:returns}(e) and (f)]. In $II$, nearby returns can still look alike, but the bands vary more in strength and position, especially for $H_\times$ [panels (g) and (h)]. The division into three radial periods already places the pericenters at similar fractional times. The changing pattern across returns therefore carries more information than the positions of the bands alone.

\subsection{Coherent accumulation at the spectral peaks}
Azimuthal alignment reveals the approximate recurrence of the radiation pattern. To relate this pattern to the peaks in Fig.~\ref{fig:spectra}, we return to the original waveforms in $I$ with the actual source azimuth and coordinate time. For peak 1, the orbital frequencies averaged over the 255 segments give $f=4\fr+2\fp\approx0.01686$ cycles per $M$, or one oscillation about every $59.3\,M$. At this frequency we measure how much of the Fourier amplitude is retained when the contributions from different segments are added.

For each segment $s$, we calculate the complex Fourier amplitudes of the two polarizations at $f$. Each amplitude records the magnitude and phase of that frequency component. We use the original samples at times $t_j$ with spacing $\Delta t$ and apply no window. All segments share a single coordinate time origin $t_0$, so the Fourier phase includes the time elapsed between returns. We collect the two amplitudes in $\bm Z_s(f)=(Z_{+,s}(f),Z_{\times,s}(f))$ and define the ratio $R(f)$ by
\begin{align}
 \bm Z_s(f)&=\Delta t\sum_{t_j\in s}(H_+,H_\times)_j
                  \mathrm{e}^{-2\pi\mathrm{i} f(t_j-t_0)},\nonumber\\
 R(f)&=\frac{\|\sum_s\bm Z_s(f)\|}{\sum_s\|\bm Z_s(f)\|}.
 \label{eq:R}
\end{align}
Here $\|\cdot\|$ is the Euclidean norm of the two-component complex amplitude vector,
\[
 \|\bm Z_s(f)\|=\sqrt{|Z_{+,s}(f)|^2+|Z_{\times,s}(f)|^2}.
\]
The numerator is the magnitude of the sum of the segment contributions. The denominator sums their individual magnitudes. If all nonzero vectors are positive real multiples of the same vector, $R=1$. Cancellation between returns reduces $R$. For the full waveform at the predicted frequency of peak 1, $R=0.890$, so the sum retains about $89\%$ of the amplitude obtained for perfect alignment.

For the two strongest peaks, the full waveform retains a large fraction of the amplitude across successive returns (Table~\ref{tab:return-coherence}). The full waveform at peak 11 shows stronger cancellation. Its dominant $|m|=1$ group, considered on its own, still gives $R=0.932$. The 255 complete returns contain 765 radial periods and 1275 polar turning points of the chosen type. For the averages over these returns alone, $5\fr=3\ft$, so the two candidate combinations for each peak in Table~\ref{tab:peaks} predict the same frequency. Thus $R$ measures coherent accumulation at that frequency but cannot distinguish the two assignments.

\begin{table}[tb]
 \caption{Amplitude ratio $R$ for 255 complete return segments at three frequencies predicted by the orbit. Each prediction uses the orbital frequencies averaged over these same segments. Both of the last two columns include the two polarizations. The third column uses the full waveform. The last uses only the azimuthal group that dominates each peak.}
 \label{tab:return-coherence}
 \begin{ruledtabular}
 \begin{tabular}{cccc}
 Peak rank & Dominant $|m|$ & Full waveform & Dominant group \\
 1  & 2 & 0.890 & 0.932\\
 2  & 2 & 0.896 & 0.941\\
 11 & 1 & 0.350 & 0.932
 \end{tabular}
 \end{ruledtabular}
\end{table}

The approximate recurrence of the source configuration provides a possible explanation for the coherent accumulation of selected Fourier components. Let $\Delta\phi_s$ be the azimuth swept out during the return time $P_s$. For an azimuthal harmonic
proportional to $\mathrm{e}^{\mathrm{i}m\phi}$, the source rotation introduces a phase shift $m\Delta\phi_s$, while the Fourier factor introduces a phase shift $-2\pi fP_s$. If the source configurations of successive returns are otherwise similar, the
corresponding Fourier phase difference is approximately
\begin{equation}
    \Delta\Psi_s(f)\approx m\Delta\phi_s-2\pi fP_s.
\end{equation}

Near the $3{:}5$ resonance, we have $\bar f_r P_s\approx 3$ and $\bar f_\theta P_s\approx 5$. For a combination frequency $f=n\bar f_r+k\bar f_\theta+m\bar f_\phi$, if $2\pi\bar f_\phi P_s\approx\Delta\phi_s$, the phase difference becomes
\begin{equation}
    \Delta\Psi_s(f)\approx-2\pi(3n+5k).
\end{equation}
Since $n$ and $k$ are integers, the corresponding Fourier contributions can accumulate approximately in phase, provided that the accumulated phase mismatch remains small over successive returns.

The approximate waveform recurrence in interval $I$ [Fig.~\ref{fig:returns}(e) and (f)] and the high values of $R$ for the dominant azimuthal groups in Table~\ref{tab:return-coherence} support this interpretation of the persistence of selected
combination-frequency peaks during transient resonance.

\section{Discussion and conclusions}\label{sec:discussion}
Gravitational waves carry a direct record of the orbital motion that generates them, so the spectrum offers a natural place to look for the dynamical imprint of orbital nonintegrability. In this work, we have shown how the dynamical information associated with a transient orbital resonance is encoded in the gravitational radiation of a neutral test particle orbiting a magnetized Schwarzschild black hole. Over the near-$3{:}5$ resonant interval, we find distinct spectral peaks near integer linear combinations of the mean orbital frequencies. Once we assign the harmonic indices from orbital information, three selected spectral peaks yield a radial-to-polar frequency ratio of approximately 0.60001, close to the resonant value of 3/5. This result shows that the gravitational-wave spectrum retains information about the underlying orbital resonance over a finite near-resonant interval.

The approximate recurrence of the radiating source configuration provides a physical interpretation of the persistence of these spectral peaks. After we align the initial azimuths of successive return segments, both gravitational-wave polarizations exhibit approximately recurring patterns, which indicates that the source repeats itself up to a rotation about the magnetic field axis. Furthermore, the complex Fourier amplitudes of the original waveforms reveal coherent accumulation of selected harmonic components across successive returns. These results suggest that gravitational radiation preserves the local dynamical regularity associated with a transient resonance even when the underlying orbital motion is chaotic on longer time scales.

We note that our analysis is restricted to a single conservative orbit at a fixed observer inclination within the numerical kludge mass quadrupole approximation, and we neglect radiation reaction and wave scattering by spacetime curvature. In addition, both the azimuthal alignment and the identification of the harmonic indices rely on information about the source trajectory. Since regular near-resonant Kerr orbits can also exhibit approximate recurrence, waveform recurrence alone cannot serve as a unique signature of orbital nonintegrability.

At last we would like to say something about the future work. First, whether the onset, persistence, and disappearance of such recurrence in a continuous gravitational-wave signal can distinguish resonance stickiness from regular near-resonant motion remains an important question for future investigations. Second, extending the analysis beyond the conservative orbit and the numerical kludge approximation, with radiation reaction and wave scattering taken into account, would test how robustly the inferred frequency ratio survives in a realistic inspiral. Furthermore, establishing such a distinction could provide a promising means of probing orbital nonintegrability and possible departures from the Kerr geometry.

\begin{acknowledgments}
This work was supported by the National Natural Science Foundation of China under Grants No.\ 12235019 and No.\ 12275106.
\end{acknowledgments}
\bibliographystyle{apsrev4-2-jcap}
\bibliography{references}
\end{document}